# Attitudinal and Behavioral Correlates of Verbatim AI-Output Submission

## —A Survey of 535 Japanese University Students—

Sachiko Kimura[*1,*2], Shin-nosuke Ishikawa[*2]

## Abstract

Generative artificial intelligence (AI) can complete many assignments intended for beginner and intermediate language learners. In August 2025, we conducted an anonymous online survey of 535 Japanese university students who had used generative AI for foreign language learning. Overall, 36.3% reported submitting unedited AI output as their answer to a foreign language assignment. This figure exceeded those reported in surveys of general coursework in the UK, the US, Italy, and Japan (0.3%–25.8%), although differences in sampling and question wording limit direct comparison. In a logistic regression of 296 complete cases, greater trust in AI output, more frequent comparison of outputs across tools, and greater anxiety when AI was unavailable were independently associated with higher odds of verbatim submission. Students who compared outputs were more likely to trust AI and reported more hours of AI use per week. Such comparisons may not always reflect critical evaluation, although respondents’ reasons for comparing outputs were not assessed. As reasons for verbatim submission, respondents cited time pressure, the lack of an explicit prohibition, and difficulty completing assignments independently. The findings have implications for assignment design, explicit AI-use policies, and process-based assessment.

＊1: Department of German, Faculty of Foreign Languages, Dokkyo University
＊2: Graduate School of Artificial Intelligence and Science, Rikkyo University

# 1. Introduction

The rapid diffusion of generative artificial intelligence (AI) has changed how university students study. Recent surveys suggest very high levels of adoption in several countries. According to a survey of 1,054 university students conducted in December 2025, 95% of undergraduate students in the United Kingdom use AI [1]. Comparable studies have also reported high rates elsewhere: 85% in the United States [2], 86.3% in Japan [3], 94% in France [4], 93% in Singapore [5], and 99% in China [6]. In Germany, only 6.1% of students reported having no experience with AI in the 2024/25 winter semester [7].

Generative AI enables learners to engage in personalized learning suited to their individual level of understanding, and the immediate feedback it provides tends to enhance motivation [8,9]. It also offers benefits such as round-the-clock availability and the psychological comfort of being able to ask any question without fear of being reprimanded [10,11], and the use of generative AI for learning has been an active area of research. The ability to make effective use of generative AI will undoubtedly be a required skill in the years to come. At the same time, some students copy and paste AI-generated output and submit it as their own reports or answers. Depending on course policies and disclosure requirements, such behavior may range from inappropriate learning practice to academic misconduct, but in all cases it raises concerns about learning, assessment validity, and transparency [12,13,14]. As OpenAI itself acknowledged at an early stage,[1] no tool yet exists that can detect AI-generated content with perfect reliability,[2] and effective countermeasures are needed.

With the widespread use of AI, concerns about AI dependency have emerged in several domains, including education and mental health [17,18]. In educational settings, while declines in critical thinking ability are also problematic [19,20], verbatim submission of AI output is a particularly noteworthy form of over-reliance. When students offload assignments to AI and submit the output without modification, their own competence does not develop, and fair assessment becomes difficult when comparing such students with those who have engaged seriously with the work on their own [16,21].

This study treats verbatim AI-output submission as the focal behavior and asks what patterns of AI use and acceptance are associated with it. We use foreign language learning as the observational context for two reasons. First, large language models (LLMs) and neural machine translation (NMT) have achieved strong performance on foreign language tasks, and most tasks found in beginner-to-intermediate university foreign language assignments fall well within the capabilities of current AI tools, so the incentive to rely on AI is high.[3] Second, independent written production in a foreign language is demanding [22], so unlike in native-language coursework, students under pressure may resort to copying and pasting [23,24,25]. Foreign language learning is thus a revealing case through which AI use and acceptance behavior can be observed, without implying that the resulting estimates generalize directly to all domains of higher education.

The research questions guiding this study are as follows.

---

[1] OpenAI’s own AI-text classifier was withdrawn in July 2023 due to low rates of accuracy. See https://help.openai.com/en/articles/8313351 and https://observer.com/2023/07/openai-shut-ai-classifier/.

[2] Errors occur in both directions. Stone [15] reports that 11% of students surveyed had been falsely accused of using AI (false alarms). Conversely, in a blind test of a UK university’s examination system, 94% of entirely AI-written submissions went undetected (misses) [16].

[3] The questionnaire asked about a range of AI-based language tools, including LLMs and NMT systems. For concision, the article uses “generative AI” as an umbrella term where this does not affect the interpretation of the results.

**RQ1:** How prevalent is verbatim AI-output submission among university students who use generative AI in the context of foreign language learning?

**RQ2:** Which factors are associated with verbatim AI-output submission in foreign language assignments?

**RQ3:** What do these AI use patterns imply for the management of AI use in higher education?

The contribution of the study is to move beyond prevalence estimates and identify which self-reported attitudinal and behavioral characteristics of AI use are related to a specific, high-stakes form of over-reliance, using a large sample and placing the findings in an international context.

# 2. Related Work

## 2.1 Technology Acceptance, Trust, and AI Over-Reliance

Unlike conventional plagiarism, the misuse of generative AI to produce assignments is difficult to detect with methods that depend on string matching against existing sources, and has therefore been discussed as a novel threat to academic integrity [12]. Students’ engagement with generative AI can be situated within established accounts of how users adopt and come to depend on a technology. Models of technology acceptance [26] describe how perceived usefulness and perceived ease of use shape adoption [27,28]. As generative AI is seen as both beneficial and user-friendly, it has been widely adopted. The literature on trust in automation and trust in AI has long examined how users calibrate their reliance on system outputs. A central concern is not simply whether users trust automated systems, but whether they rely on them appropriately; excessive trust may result in misuse, automation bias, or over-reliance, whereby users accept automated or AI-generated recommendations uncritically even when these are erroneous or insufficiently justified [29,30,31]. Automation bias and automation-induced complacency describe cases in which users accept automated recommendations without adequate monitoring or verification. This framework is relevant to generative AI use in assignments, where students may treat fluent AI-generated text as sufficiently trustworthy and submit it without independent evaluation [32]. For foreign language assignments in particular, AI tools offer the benefits noted above, yet this very utility makes over-reliance and verbatim submission more likely to arise. The present study examines why trust in AI and habitual comparison behavior, rather than usage volume alone, emerge as the most salient independent correlates.

## 2.2 Self-Reported Verbatim Submission Across Countries

The remainder of this section summarizes findings on verbatim submission of AI output reported in prior research. This section draws on research on general coursework, supplemented by studies of partial AI use and AI-assisted coursework more broadly. Because these studies differ in sampling, survey wording, time period, and whether the denominator is all students or only AI users, they are treated as contextual reference points rather than directly comparable estimates.

### *2.2.1 United Kingdom*

In a UK-wide study exploring students’ use of generative AI, published in February 2024 by the Higher Education Policy Institute (HEPI), 1,250 undergraduate students were surveyed through UCAS in November 2023 [33]. The study found that 53% of students had used generative AI to help them prepare assessments; 3% had incorporated AI-generated text into assessments without editing. In a study also commissioned by HEPI and carried out in December 2024 by the polling firm Savanta, 1,041 undergraduate students were surveyed (with a 92% AI usage rate and 88% having used

AI for assessments) [34]; 8% of respondents reported having included AI-generated text directly in their work. A subsequent HEPI study, again conducted by Savanta in December 2025 with 1,054 undergraduates (with a 95% AI usage rate and 94% having used AI for assessments), found that the rate of students who included AI-generated text directly in their assessments had increased to 12% [1].

### *2.2.2 United States*

In the 2024 winter quarter, the University of California, Davis surveyed its entire undergraduate population of approximately 31,000 students and received 1,361 responses, with 61% of respondents reporting AI usage [35]. Of these respondents, 5% reported having used generative AI to draft an entire paper multiple times per quarter. [4] According to findings published by EDUCAUSE in April 2025, 5% of students reported using AI to generate material that they edit before submitting, and 1% said they submit generated material without editing it [36]. Paustian and Slinger [37] found that 7.2% of 153 introductory microbiology students at the University of Wisconsin-Madison (AI usage rate: 46.9%) had used LLMs to write an entire essay, and 39.2% had used them to answer questions on an exam or homework assignment. In a flash survey conducted by Inside Higher Ed in July 2025, 1,047 students from 166 two- and four-year institutions responded [2]; 85% indicated they had used generative AI for coursework in the past year, and 19% reported having used it to write full essays.

### *2.2.3 Australia*

Gruenhagen et al. [38] surveyed 337 Australian university students between April and June 2023; 79.5% had used a chatbot for one or more purposes relevant to learning and assessment, 17.8% for writing part or all of an assessment, and 7.1% for solving multiple-choice quizzes.

### *2.2.4 Italy*

Farinosi and Melchior [39] surveyed 1,366 university students from 24 Italian higher education institutions between October and December 2023. The study reported that 69.2% of respondents had used generative AI for personal projects and 38.7% had used it to help them undertake assignments or examinations. Only 0.3% selected the response “I use ChatGPT to do an assignment and then deliver it to the professor without checking or making changes,” suggesting that, in this early-period Italian sample, verbatim submission was rare.

### *2.2.5 Japan*

A questionnaire survey conducted in August 2024, targeting 1,000 students in their first to fourth year at four-year universities across Japan (overall AI usage rate: 59.0%), found that, among current users of conversational generative AI who used it to solve assignments, 7.6% used AI-generated responses without modification [40]. In a March 2024 survey by the Sendai University AI Education Research Team, 589 out of 1,688 university and graduate students (34.9%) reported having used generative AI, and of those, 25.8% had submitted AI-generated output by copying and pasting it directly [41]. In a subsequent survey conducted by the same team in March 2025, 1,148 out of 1,724 university students (66.6%) reported having used generative AI, and of those, 24.8% had submitted AI-generated output through copy-and-paste [41].

### *2.2.6 International Surveys*

The company Turnitin stated that 5% of submissions processed between January and August of 2024 globally showed more than 80% likely AI-generated content, while 17% of all submissions showed more than 20% likely AI-generated content. Additionally, 6% of submissions in higher education showed more than 80% AI content [42]. It should be noted that these figures are derived from an AI checker and do not reflect self-reported AI use by the students themselves.

[4] According to Figure 9 in [35], 91% of respondents “never” use generative AI to draft an entire paper; 5% “rarely”; 4% “sometimes”, “often”, or “very often”. The report is not fully consistent on this point.

## 3. Methods

### 3.1 Survey Design and Procedure

An anonymous online panel survey was conducted through a Japanese research company (GMO Research & AI) between August 1 and 5, 2025. The target population consisted of university students whose native language is Japanese, who had experience using generative AI for foreign language learning, and who were studying both English and at least one additional foreign language. The questionnaire comprised three screening items and 34 numbered items, with Q10 divided into two parts (see the Appendix). To reduce the psychological burden on respondents, many items included an “Other” option allowing a free response. The study was approved by the Ethics Review Committee of the Graduate School of Artificial Intelligence and Science, Rikkyo University, and informed consent was obtained from all respondents.

### 3.2 Participants

A total of 535 respondents completed the questionnaire. We examined response patterns for uniformity and found that no responses required exclusion on this basis. Respondents included 183 male (34.2%), 347 female (64.9%), 2 other (0.4%), and 3 “prefer not to answer” (0.6%); 69 first-year (12.9%), 145 second-year (27.1%), 113 third-year (21.1%), 203 fourth-year or above (37.9%), and 5 graduate students (0.9%). Respondents’ fields of study were widely distributed; the five largest categories were social sciences, 164 (30.7%); humanities, 148 (27.7%); natural sciences, 56 (10.5%); health sciences, 55 (10.3%); and engineering, 40 (7.5%). The respondents’ universities were located throughout Japan.

### 3.3 Measures

The analysis centers on items capturing AI use and acceptance. The focal outcome is verbatim AI-output submission (Q27): whether the respondent had ever submitted AI-generated output without modification as an answer for a foreign language assignment.[5] Key explanatory variables include trust in AI output (Q28), comparison of outputs from multiple AI tools (Q29), total weekly AI usage hours and the AI usage hours devoted to foreign language learning (Q10), weekly foreign language study hours (Q22), and a set of items indicative of dependency: anxiety when AI is unavailable (Q12), perceived negative effects on study or sleep from overuse (Q13), and perceived decline in independent thinking ability (Q14). Background variables include the academic deviation score (*hensachi*) of the respondent’s department (Q5) and self-reported foreign language grades (Q7). The full item wording and response options are given in the Appendix.

### 3.4 Analytical Approach

Two complementary analyses were used. First, cross-tabulations were computed between verbatim submission (yes/no) and the other closed-ended items, with associations tested by the chi-square test at the 5% level. Because these cross-tabulations were exploratory, no correction for multiple comparisons was applied; the bivariate results are used descriptively and are not treated as confirmatory evidence. Second, to identify independent correlates, a binary logistic regression was estimated with verbatim submission as the dependent variable and ten explanatory variables entered simultaneously:

[5] In the original Japanese questionnaire, this behavior was described as 「そのまま提出」(*sonomama teishutsu*; submitting as-is / without modification), a phrase commonly used to denote submitting copied text without editing; in this study we treat it as equivalent to outright verbatim submission.

AI trust, anxiety about AI unavailability, negative effects on study or sleep, perceived cognitive decline, comparison of multiple AI outputs, weekly AI usage hours, weekly AI usage hours for foreign language study, weekly foreign language study hours, academic deviation score, and foreign language grade. Likert-scale items were entered as ordinal variables. “Don’t know” responses were excluded because they indicated no clear position on the ordinal scale. Context-dependent responses (“depends on the area” for Q28 and “depends on the situation” for Q13, Q14, and Q29) were coded at the midpoint of the five-point scale because they expressed a conditional stance. Listwise deletion retained only complete cases ($n = 296$). This reduction in sample size is a limitation of the model and is considered when interpreting the results. The purpose of the regression was not to build a predictive model but to identify which factors remain independently associated with the outcome after mutual adjustment.

## 4. Results

### 4.1 Patterns of AI Use in Foreign Language Learning

When asked which AI tools they had used for foreign language learning (Q8, multiple responses permitted), respondents answered as follows: ChatGPT, 450 (84.1%); Google Translate, 237 (44.3%); DeepL Translator, 155 (29.0%); Google Gemini, 143 (26.7%); iPhone Translate app, 48 (9.0%); Microsoft Copilot, 44 (8.2%); Grok, 34 (6.4%); Papago, 28 (5.2%); Claude, 27 (5.0%); Perplexity AI, 25 (4.7%); Microsoft Translator (Bing), 22 (4.1%); DeepSeek, 15 (2.8%); and other, 1 (0.2%). Regarding the devices used (Q9, multiple responses permitted), 412 respondents (77.0%) reported using smartphones, 315 (58.9%) used PCs, 165 (30.8%) used tablets, and none selected “Other.”

The areas of foreign language learning in which AI was used, with response rates of 20% or higher, were as follows: reading, 341 (63.7%); writing, 284 (53.1%); grammar, 181 (33.8%); listening, 165 (30.8%); vocabulary learning, 132 (24.7%); speaking, 130 (24.3%); explanations of answers in textbooks and workbooks, 116 (21.7%); and summarization, 114 (21.3%) (Q23, multiple responses permitted). While reading, writing, and grammar were the most common purposes, it is noteworthy that 30.8% of respondents used AI for listening practice and 24.3% for speaking practice, particularly in light of the growing sophistication of voice capabilities in generative AI. With regard to vocabulary learning, students find AI helpful because generative AI can provide the meaning of a word within the specific context of a given passage, whereas dictionaries present numerous definitions [43].

Respondents were next asked about their reasons for using AI in foreign language learning (Q24, multiple responses permitted) (Table 1). The most frequently cited reason was efficiency, but it is notable that a substantial number of respondents selected “it is easier to ask AI questions than to ask my instructor” and “assignments are too difficult to complete on my own.” This indicates that a considerable proportion of students turn to AI rather than to instructors or peers when they encounter difficulties. Furthermore, some respondents emphasized emotional factors such as enjoyment or receiving praise.

**Table 1** Reasons for Using AI in Foreign Language Learning
(Multiple Responses Permitted; $n = 535$)

| Reason | n | % |
| --- | ---: | ---: |
| AI enables more efficient learning | 301 | 56.3 |
| Easier to ask AI than my instructor | 166 | 31.0 |
| Assignments too difficult on my own | 127 | 23.7 |
| Interacting with AI is enjoyable | 109 | 20.4 |
| AI praises me | 95 | 17.8 |
| Too busy for sufficient study time | 59 | 11.0 |
| Other | 4 | 0.7 |

Of the respondents’ average weekly AI usage time of 7.63 hours, an average of 3.85 hours was devoted to foreign language learning (Q10), meaning that 50.5% of total AI usage time was spent on foreign language study. In addition, AI usage for foreign language learning (3.85 hours) accounted for 74.8% of the average weekly foreign language study time of 5.15 hours (Q22). The high proportions both of AI usage time devoted to foreign language learning and of foreign language learning time involving AI use point to a deep interconnection between foreign language study and AI use among the respondents.

## 4.2 AI Use for Foreign Language Assignments

In response to “Have you ever used AI for homework in your foreign language classes?”, 379 students (70.8%) answered “yes” and 156 (29.2%) answered “no” (Q25). For students who used AI for homework, the most common free-text reasons were: “cannot understand / solve the problems on my own,” 173 (45.6%); “efficient / convenient,” 28 (7.4%); “want to check whether my answers are correct,” 26 (6.9%); and “no time / to save time,” 19 (5.0%). Nearly half reported using AI because they could not complete tasks independently. Two respondents noted that because their homework was in a short-answer format, AI use would not be detected. Conversely, for those who did not use AI for homework, the most common responses were: “no particular reason,” 68 (43.6%); “want to solve problems on my own / to develop my abilities,” 39 (25.0%); “I can manage on my own / no need,” 9 (5.8%); and “AI use is prohibited / risk of being caught,” 8 (5.1%). Seven students reported that they had no homework assignments.

Among the 379 respondents who had used AI for foreign language homework, a follow-up question asked whether time constraints were a factor (Q26, Table 2). In total, 61.5% selected either “main reason” or “one of the reasons,” indicating that time pressure is a major factor for many students who use AI for homework, although “cannot solve on my own” was the most frequent free-text reason.

**Table 2** Responses to “Is Time Pressure a Reason for Using AI for Foreign Language Homework?” (n = 379)

| Response | n | % |
| --- | ---: | ---: |
| Time pressure is the main reason | 66 | 17.4 |
| Time pressure is one of the reasons | 167 | 44.1 |
| Time pressure is not a factor | 94 | 24.8 |
| It depends on the situation | 13 | 3.4 |
| I don’t know | 39 | 10.3 |
| Other | 0 | 0.0 |
| Total | 379 | 100.0 |

## 4.3 Prevalence of Verbatim AI-Output Submission

Respondents were asked “Have you ever submitted AI-generated output without modification as your answer for a foreign language assignment?” (Q27). Of the 535 respondents, 194 (36.3%) answered “yes” and 341 (63.7%) answered “no.” Thus, more than one-third of all respondents reported having submitted AI output verbatim for a foreign language assignment at least once.[6]

Prior research on general coursework (Section 2) is summarized in Table 3 to situate the present findings in the context of previous survey results. Data from prior studies that did not distinguish between partial and full AI use, or that reported AI-detector results, are excluded from the table. Because question wording, sampling, and time periods differ across studies, these figures should not be compared statistically; we therefore limit ourselves to observations about broad trends. Nevertheless, the verbatim submission rate observed in this study appears higher than rates reported in prior research, though the comparison is illustrative rather than statistically rigorous. This pattern is consistent with the argument that the behavior may occur at a higher rate in foreign language assignments than in coursework generally, given the capability gap between beginner-to-intermediate students and AI in this domain.

[6] The ratio of the number of respondents reporting verbatim submission (194) to the number reporting AI use for homework (379) was 51.2%.

**Table 3** Self-Reported Use of AI-Generated Text in Assignments
General Coursework (Prior Studies) vs. Foreign Language Assignments (Present Study)

| Country | Organization | Period | Verbatim use unless noted | Total n |
| --- | --- | --- | --- | ---: |
| *Prior studies: General coursework across disciplines* | | | | |
| UK | HEPI | Nov. 2023 | 3% | 1,250 |
| | HEPI | Dec. 2024 | 8% | 1,041 |
| | HEPI | Dec. 2025 | 12% | 1,054 |
| USA | Univ. of Wisconsin | Fall 2023 | 7.2% used AI to write a full essay | 153 |
| | UC Davis | Winter 2024 | 5% used AI to draft a full paper | 1,361 |
| | EDUCAUSE | Mar. 2024–Jan. 2025 | 1% | 6,468 |
| | Inside Higher Ed | Jul. 2025 | 19% used AI to write a full essay | 1,047 |
| Italy | Farinosi & Melchior | Oct.–Dec. 2023 | 0.3% | 1,366 |
| Japan | Sendai Univ. | Mar. 2024 | 25.8% of AI users (9.0% of all) | 1,688 |
| | Student Attitudes Survey | Aug. 2024 | 7.6% of 281 assignment AI users | 1,000 |
| | Sendai Univ. | Mar. 2025 | 24.8% of AI users (16.5% of all) | 1,724 |
| *Present study: Foreign language assignments only* | | | | |
| Japan | The present study | Aug. 2025 | 36.3% of respondents; all were AI users | 535 |

When those who had submitted AI output verbatim were asked their reasons in an open-ended format (Q27), the five most common responses were: “lack of time / too busy / approaching deadline,” 56 (28.9%); “not prohibited / told it is allowed,” 32 (16.5%); “cannot do it myself / too difficult,” 24 (12.4%); “easy / bothersome,” 21 (10.8%); and “no particular reason,” 18 (9.3%). Among students who had not done so, the top five reasons were: “no particular reason,” 81 (23.8%); “it is prohibited / misconduct,” 72 (21.1%); “there are penalties if caught / I would not receive course credit,” 43 (12.6%); “want to do it myself,” 43 (12.6%); and “AI can be wrong,” 19 (5.6%). These responses indicate that time pressure and inability to complete work mainly motivate the behavior, while explicit prohibition discourages it.

These motivations are partially consistent with prior research. Paustian and Slinger [37] reported that students who used LLMs in ways they thought others might consider unethical often cited time pressure / stress (47.4%) and failure to find an answer on their own (19.3%). Flaherty [2] reported time pressure (27%) and grade pressure (37%) as commonly cited motivations for peers’ misuse of AI, alongside low concern for academic integrity policies (26%).

## 4.4 Bivariate Associations

To explore factors related to verbatim submission, cross-tabulations were conducted between verbatim submission experience (yes/no) and other closed-ended questionnaire items. The items that showed statistically significant associations at the 5% level are listed below in order of significance.

*Higher verbatim submission rates were associated with:*

- Having used AI for foreign language homework ($p < .001$) (Q25)
- Trust in AI ($p < .001$) (Q28)
- Anxiety when AI is unavailable ($p < .001$) (Q12)
- Concern about difficulty in foreign language learning if AI were unavailable ($p < .001$) (Q32)
- Perceived decline in thinking ability due to AI use ($p < .001$) (Q14)
- Perceived negative impacts on study or sleep due to AI overuse ($p < .001$) (Q13)

- Usually comparing outputs from multiple AI systems ($p = .010$) (Q29)
- Selecting “AI responds immediately” ($p = .012$) and “AI does not get angry when I make mistakes” ($p = .045$, marginal) as advantages of AI (Q15)
- Academic deviation score (*hensachi*) of 50–54.9 ($p = .0497$, marginal) (Q5)[7]

*Lower verbatim submission rates were associated with:*

- Rarely comparing outputs from multiple AI systems ($p = .001$) (Q29)
- Foreign language course grades of 90 or above ($p = .004$) (Q7)
- Use of DeepL Translator ($p = .007$) (Q8)
- Academic deviation score (*hensachi*) of 70 or above ($p = .012$) (Q5)
- Using a PC when using AI ($p = .012$) (Q9)
- Selecting “I want to learn about foreign cultures, history, etc.” ($p = .020$) or “I want to broaden my international perspective” ($p = .044$, marginal) as learning goals (Q21)
- Studying German as the second foreign language ($p = .021$) (Q6)
- Studying foreign languages 10+ hours per week ($p = .041$, marginal) (Q22)

Taken descriptively, these exploratory results indicate that students who had never submitted AI output verbatim were more likely to have foreign language grades of 90 or above, to be enrolled in departments with deviation scores of 70 or above, and to study foreign languages for 10 or more hours per week. In other words, students with strong foreign language proficiency and those who devote sufficient time to language study are less inclined to engage in verbatim submission. Respondents who had submitted AI output verbatim showed higher levels of self-reported trust in AI and were more likely to compare output from multiple AI tools. They also reported feeling anxious or helpless when unable to use AI, and perceived declines in thinking ability and negative effects on study or sleep due to excessive AI use. Moreover, students with verbatim submission experience had longer AI usage time: their average weekly AI usage was 8.81 hours (of which 4.61 hours were for foreign language learning), compared to 6.95 hours (3.42 hours) for those without such experience.

## 4.5 Independent Correlates: Logistic Regression

A binary logistic regression was conducted with verbatim submission (yes/no) as the dependent variable and the ten explanatory variables described in Section 3 entered simultaneously ($n = 296$). Figure 1 shows the adjusted odds ratios and their 95% confidence intervals. The verbatim submission rate among respondents included in the regression (36.8%) was close to the full-sample rate (36.3%) and did not differ significantly from the rate among those excluded (35.6%; $\chi^2(1) = 0.04$, $p = .833$, with Yates’ continuity correction). This reduces concern that the analytic subsample differed from the full sample with respect to the outcome, although selection bias in other characteristics cannot be ruled out. The overall model was statistically significant ($\chi^2(10) = 43.44$, $p < .001$; Hosmer-Lemeshow $\chi^2(8) = 5.29$, $p = .726$; McFadden pseudo-$R^2 = .112$, AUC = .726). Of the ten variables, three were independently significant: AI trust (OR = 1.53, 95% CI [1.12, 2.08], $p = .007$), comparison of multiple AI outputs (OR = 1.34, 95% CI [1.06, 1.70], $p = .015$), and anxiety about AI unavailability (OR = 1.31, 95% CI [1.02, 1.69], $p = .032$). Greater trust in AI output, more frequent comparison of multiple AI tools, and greater anxiety when AI is unavailable were therefore associated with higher odds of self-reported verbatim submission. Other variables that were significant in the bivariate analyses were no longer significant after controlling for the remaining variables, suggesting that these factors were interrelated. As a robustness check, the regression was also estimated using only the strict four-category coding (excluding all context-dependent responses; $n = 221$); the results were consistent, with trust ($OR = 1.52$, $p = .019$) and comparison ($OR = 1.37$, $p = .021$) remaining significant and anxiety no longer reaching statistical significance ($OR = 1.27$, $p = .111$).

[7] As the deviation score was self-reported and varies depending on the company that calculates it, it should be regarded as approximate rather than a precise classification.

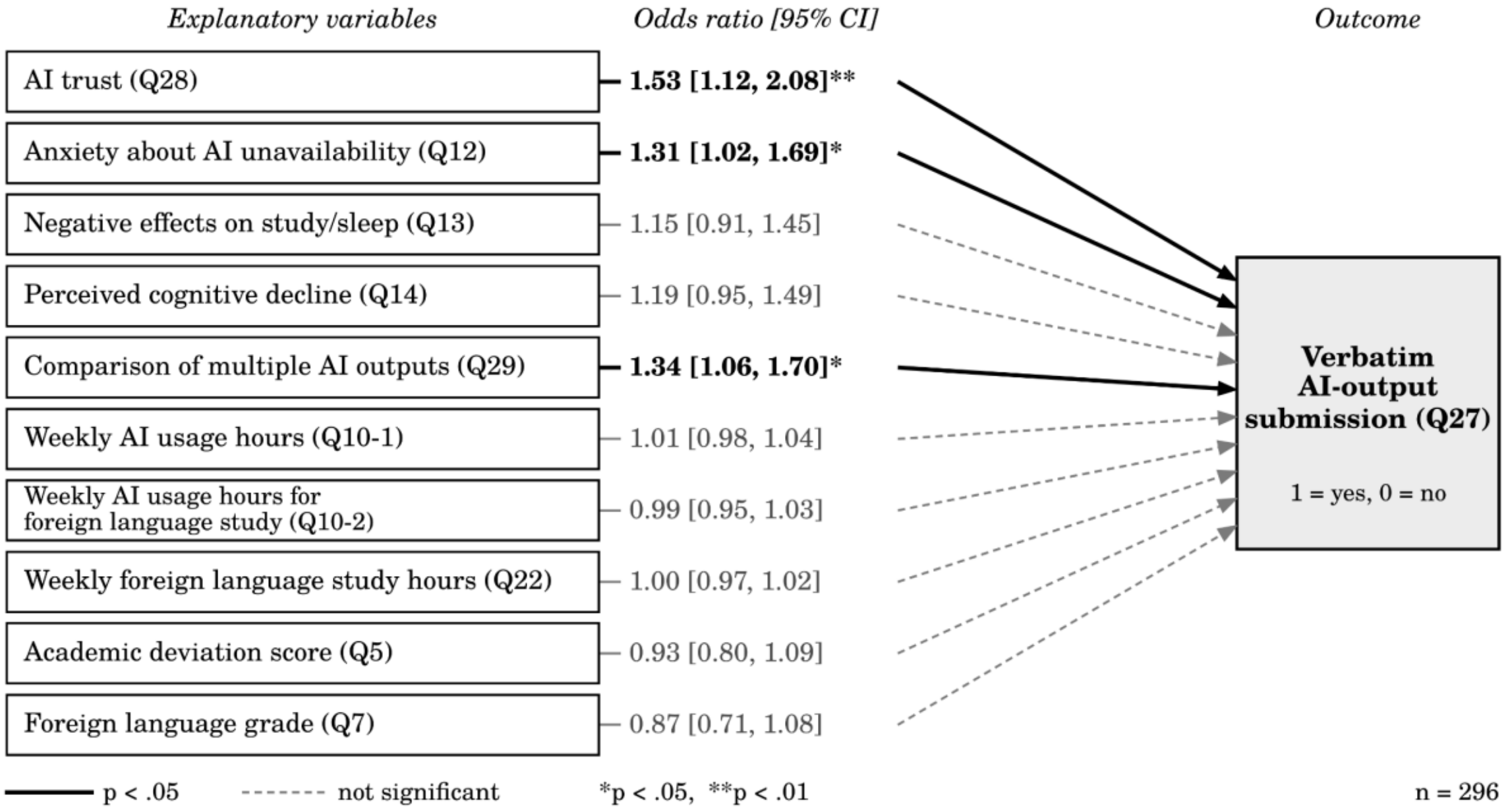

**Figure 1** Path diagram of the logistic regression model for verbatim AI-output submission

Note: Values are adjusted odds ratios per one-unit increase, with 95% confidence intervals. Higher values of each variable indicate a higher level (e.g., greater trust, higher grades). Arrows represent associations estimated by the model and do not imply causal direction.

## 4.6 Trust and Comparison Behavior

A particularly noteworthy finding is that respondents who had submitted AI output verbatim were more likely to “usually compare” output from multiple AI tools, while those who had not were more likely to “rarely compare.” A cross-tabulation of the degree of trust in AI for foreign language learning and the frequency of comparing outputs from multiple AI tools yielded the results shown in Table 4 (responses such as “I don’t know” were excluded). Respondents with stronger trust in AI exhibited higher verbatim submission rates. The difference between the “Trust + Compare” group (111/232, 47.8%) and the “Do not trust + Do not compare” group (4/29, 13.8%) was statistically significant in a chi-square test on this 2×2 comparison ($\chi^2(1) = 10.78$, $p = .001$, with Yates’ continuity correction; $OR = 5.73$). Among students who trust AI, comparison may function as a way to select a preferred output for direct submission; however, the survey did not directly measure respondents’ motivations for comparing outputs, and this interpretation remains inferential. Consistent with this interpretation, respondents who trust AI reported longer weekly AI use (8.63 hours total; 4.44 hours for foreign language learning) than those who do not (5.52; 2.10). Respondents who compare outputs from multiple AI tools ($n = 316$) likewise reported longer weekly AI use (8.25 hours total; 4.06 hours for foreign language learning) than those who do not ($n = 111$; 5.25 and 2.78 hours), and both differences were significant in a Mann-Whitney U test ($p < .001$). These groups are larger than those in Table 4 because Table 4 also excludes respondents who gave no clear answer about trust. Nearly three years after the release of ChatGPT-3.5 on November 30, 2022, students appear to have developed a certain degree of practical proficiency in using generative AI.

**Table 4** Trust in AI, Comparison of Multiple AI Outputs, and Verbatim Submission Rate

| Group | Verbatim submission rate |
| --- | ---: |
| Trust AI + Compare (n = 232) | 47.8% |
| Trust AI + Do not compare (n = 63) | 31.7% |
| Do not trust + Compare (n = 43) | 25.6% |
| Do not trust + Do not compare (n = 29) | 13.8% |

The lower verbatim submission rate among PC users may reflect a tendency toward more deliberate study, as using a PC requires more setup time than a smartphone. The reason for the lower rate among those who study German remains unclear and warrants further investigation.

## 5. Discussion

### 5.1 Comparison with Prior Surveys

The verbatim submission rate observed in the present study (36.3%) is higher than any rate reported in the prior surveys summarized in Table 3 (0.3%–25.8%). Part of this difference reflects how the samples are defined. All respondents in the present study were users of generative AI, whereas the HEPI surveys of 2023–2025 [1,33,34], for example, report rates among all students surveyed. Timing matters as well: in these three surveys, the rate rose from 3% in November 2023 to 12% in December 2025, and the present survey was conducted in August 2025. Even among AI users, however, the rates reported in the Japanese surveys (7.6%–25.8%) [40,41] are lower than the rate in the present study, which suggests that sample definition and timing alone do not account for the difference.

The higher rate in foreign language assignments than in general coursework may reflect a factor specific to language production. Even under time pressure or when faced with a difficult task, students working in their native language may still be able to produce some form of answer independently. In a foreign language, however, independent written production is much more demanding [22]. When generative AI, whose foreign language proficiency typically exceeds that of most students, is readily available, students may be more tempted to fall back on verbatim submission as an immediate expedient. This interpretation is inferred from patterns in the open-ended responses, not from direct interviews, and should be regarded as tentative, awaiting further investigation.

A further point concerns respondents’ fields of study, which most of the prior surveys do not describe. Some, however, describe the courses or disciplines represented in their samples. Paustian and Slinger [37] surveyed a single introductory microbiology course; in Gruenhagen et al. [38], the two largest fields were business and management (21.1%) and health services and support (18.1%); and in Farinosi and Melchior [39], they were industrial and information engineering (26.6%) and computing and ICT (20.1%). These surveys do not report verbatim submission by field of study. Within the present sample, the verbatim submission rate did not differ significantly across fields of study (30.0%–40.0% in the six fields with 30 or more respondents; $\chi^2(5) = 2.01$, $p = .848$).

### 5.2 Trust, Comparison Behavior, and Anxiety as Independent Correlates

The regression results point to a specific pattern associated with verbatim AI-output submission. Of ten candidate variables, three remained independently associated with the outcome after mutual adjustment: trust in AI output, the habit of comparing outputs from multiple AI tools, and anxiety about AI unavailability. Usage volume alone was not independently associated with the behavior. The association between trust and verbatim submission is consistent with accounts of trust in automation in which it is miscalibrated trust, rather than exposure as such, that is associated with users accepting system output uncritically [29]. The independent contribution of anxiety suggests that emotional dependence on AI access may also play a role, although the cross-sectional design cannot rule out the possibility that students who already rely on AI subsequently develop both greater trust and greater anxiety (reverse causality), or that unmeasured factors influence all three variables.

The comparison finding is the most counterintuitive of the three and deserves attention. Comparing the outputs of several AI tools is often assumed to indicate critical engagement. The present findings complicate this assumption: among students who reported trusting AI, frequent comparison was associated with higher rates of verbatim submission, and comparison behavior tended to co-occur with high trust and heavy AI use. One interpretation consistent with the data is that, for some students, comparison may function less as a means of critical verification than as a way of selecting the most acceptable output for direct submission. This possible mechanism resembles the pattern described in research on AI over-reliance, in which an action that appears to add scrutiny instead streamlines acceptance [29,31]. However, the survey did not directly measure respondents’ motivations for comparing outputs, and alternative explanations cannot be excluded; direct measurement of comparison motivations is needed in future research. The point is therefore not that comparison should be discouraged, but that simply instructing students to compare AI outputs is insufficient unless the comparison is embedded in a task that requires independent reasoning and explanation.[8]

### 5.3 Practical Implications

The following implications focus on reducing AI over-reliance in learning contexts. Before turning to the present findings, we note two recommendations from prior work. The OECD [14] distinguishes between “fast AI” and “slow AI” approaches: the fast approach, such as last-minute verbatim submission, leads to overdependence, whereas the recommended slow approach emphasizes starting with one’s own thinking and using AI as a “colleague” for feedback. Gruenhagen et al. [38] recommend systematic instruction on the ethical use of generative AI and academic integrity from an early stage, together with concrete classroom practices and clear assessment criteria; the systematic review by Bittle and El-Gayar [21] likewise emphasizes institutional responses that go beyond reliance on detection alone.

Building on these prior recommendations, the present findings suggest several additional implications. These are inferred from the survey patterns and open-ended responses; empirical evaluation of their effectiveness remains for future work.

*Address time pressure through assignment design.* The most frequently cited reason for verbatim submission was lack of time (28.9%), and 61.5% indicated that time pressure was a reason for using AI on homework. While students’ own time management matters, instructors can also design assignments so that deadlines from multiple courses do not converge, and verify that assigned workloads are not excessive.

*Calibrate task difficulty to student proficiency.* Of those who submitted AI output verbatim, 12.4% cited an inability to complete the work independently, and in the open-ended responses 45.6% of homework AI users cited an inability to understand or solve problems on their own. If difficult assignments simply push students toward verbatim AI-output submission, the pedagogical value of the task is lost; calibrating difficulty to the enrolled cohort each term is preferable to reusing fixed tasks.

[8] As generative AI tools proliferated in 2023, it became common practice for educators to advise students to compare outputs from multiple AI tools as a means of critically evaluating AI-generated content.

*Address signs of dependency.* Anxiety about AI unavailability was independently associated with verbatim submission in the regression, and students who submitted AI output verbatim also reported longer AI usage time and, in the bivariate analyses, significantly greater perceived negative effects on study or sleep. It is plausible that some of these students show signs of AI dependency [44]. Instructors should be alert to such signs and, where warranted, refer students to academic counseling or learning support services. Educational programs that promote self-awareness about AI use patterns may also help students recalibrate their reliance.

*Establish explicit AI-use policies.* “Not prohibited / told it is allowed” was the second most common reason for verbatim submission (16.5%), while “it is prohibited / misconduct” was the second most common reason for *not* doing so (21.1%). Specifying how and to what extent AI may be used, per course or per assignment, helps students understand both permitted ethical uses and boundaries [45]. Broader literacy education on the ethical use of AI is likely necessary as well.

*Make comparison a learning step, not a shortcut.* Because comparison of multiple outputs was associated with higher verbatim submission among trusting students, instructing students simply to “compare AI outputs” is insufficient. Assignments should explicitly require students to construct their answers in their own words after consulting AI, so that comparison becomes a step in the learning process rather than a possible means of selecting an output to submit.

*Support intrinsic motivation.* Students who selected “I want to learn about foreign cultures, history, etc.” or “I want to broaden my international perspective” as learning goals showed significantly lower verbatim submission rates. Integrating cultural and intercultural content—for example, through a content-and-language-integrated-learning (CLIL) approach—may help sustain intrinsic motivation and reduce reliance on verbatim submission.

*Shift toward process-based assessment.* As 36.3% of respondents reported verbatim submission and no AI-detection tool achieves perfect accuracy, assessing out-of-class written work at face value may no longer be sufficient. A shift toward process-based assessment—grading in-class activities, staged drafts, oral presentations, or project-based learning—would reduce the incentive for verbatim submission by making the learning process itself the object of evaluation. Consistent with this, the Inside Higher Ed survey reports that students overwhelmingly want institutions to address academic integrity through proactive rather than punitive approaches [2].

### 5.4 Limitations

Some limitations should be acknowledged. The sample is limited to AI users, excluding non-users’ perspectives, and the online panel may overrepresent digitally proficient respondents. All data are self-reported. Because verbatim submission of AI output may constitute academic misconduct and is difficult to verify through behavioral observation or direct questioning—which risks damaging the student’s dignity and may be perceived as harassment—an anonymous survey was the most feasible approach. However, social desirability bias may have led to underreporting. Respondents may also have interpreted “without modification” with some variation. Several constructs (e.g., AI trust, anxiety) were measured with single items rather than multi-item validated scales; this was a trade-off to keep the 34-item questionnaire at a manageable length, and incorporating validated instruments is a direction for future work. As the cross-tabulations were exploratory, no correction for multiple comparisons was applied, and results near the .05 threshold should be interpreted with caution. The cross-sectional design precludes causal inference; in particular, reverse causality cannot be ruled out. In the logistic regression, excluding “don’t know” responses and applying listwise deletion reduced the analytic sample to 296 complete cases; the verbatim submission rate among these respondents (36.8%) was close to the full-sample rate (36.3%), suggesting that selection bias with respect to the dependent variable was minimal. A further limitation is that the survey did not measure factors such as assignment type and perceived risk of detection, which may also be associated with verbatim submission. Finally, the study observes AI use behavior within a single domain (foreign language learning) in a single country; the extent to which the findings generalize to other domains and contexts is an empirical question that remains to be tested.

## 6. Conclusion

This study examined verbatim AI-output submission as a behavioral lens on AI use and acceptance among university students, using foreign language learning as the observational context and drawing on international comparisons throughout. The findings describe associations observed within a Japanese foreign-language-learning sample; they do not establish causal mechanisms.

With regard to RQ1, 36.3% of respondents who had used AI for foreign language learning reported having submitted AI output verbatim. Although direct statistical comparison is constrained by differences in sampling and question wording, this rate appears higher than rates observed in surveys of general coursework, consistent with the argument that the high proficiency of AI in foreign languages raises the incentive to rely on AI.

With regard to RQ2, a binary logistic regression with ten explanatory variables entered simultaneously found that three were independently significant: trust in AI output, the habit of comparing outputs from multiple AI tools, and anxiety about AI unavailability. Usage volume was not significantly associated with the behavior. Notably, comparison behavior co-occurred with high trust and heavy use; one interpretation consistent with the data is that, for some students, comparison may have functioned as a way of selecting an AI output rather than as a means of critical evaluation, although the survey did not directly measure comparison motivations.

With regard to RQ3, the findings point to implications for managing AI use in higher education, including addressing time pressure through assignment design, calibrating task difficulty, establishing explicit AI-use policies, requiring students to construct answers in their own words rather than merely comparing outputs, and shifting toward process-based assessment. Empirical evaluation of these interventions is needed.

In future research, the authors plan to continue investigating verbatim submission of AI-generated output in foreign language assignments. The development and use of validated multi-item scales for AI trust and dependency in educational contexts are also important directions.

## Ethical Considerations

This study was approved by the Ethics Review Committee of the Graduate School of Artificial Intelligence and Science, Rikkyo University (Approval Number RAIER-2506-002). All participants provided informed consent for the use of their responses for educational and research purposes. The survey was conducted through a commercial online panel; respondents received panel points as compensation. The questionnaire was anonymous, and no personally identifiable information was collected. To reduce the psychological burden on respondents, many items included an “Other” option allowing a free response.

Portions of this survey dataset have been analyzed in prior Japanese-language publications by the first author, addressing different research questions. An earlier analysis of an extended sample of 564 respondents that included students who had not selected a second foreign language reported on overall patterns of foreign language learning experience in the context of German language education, without addressing AI use [46]. A separate study used four items from the present questionnaire (anxiety when AI is unavailable, perceived negative effects on study or sleep, perceived decline in independent thinking, and time pressure as a reason for using AI in coursework) to discuss AI dependency in general university learning, without analyzing verbatim AI-output submission or its correlates [47]. Preliminary findings on AI dependency were also presented at the Japan Society for Educational Technology Spring National Conference 2026 [44]. Descriptive and cross-tabulation results on verbatim submission were presented in Japanese at the 40th Annual Conference of the Japanese Society for Artificial Intelligence [48]; the present manuscript adds the logistic regression and the international comparison.

## Acknowledgment

The original manuscript was prepared by the authors. Claude (Anthropic) was used to assist with English-language polishing and editing. No AI system was used to generate the data or determine the conclusions. The authors take responsibility for the final content.

# Appendix. Questionnaire Items and Response Options

This appendix presents the complete list of items and response options from the “Questionnaire on AI use in foreign language learning,” conducted in August 2025. The questionnaire was originally administered in Japanese; the English translations below are provided by the authors.

## A.1 Overview

**Date of implementation:** August 1–5, 2025

**Data collection method:** Online panel survey

**Target population:** University students whose native language is Japanese, who are studying English and at least one other foreign language, and who have experience using generative AI for foreign language learning

**Screening criteria:** Respondents were required to meet all of the following conditions: (1) their native language is Japanese and they studied English in elementary, junior high, and high school; (2) they have been studying English and at least one foreign language other than English (a second foreign language) at university for 13 months or longer; and (3) they have used generative AI (large language models such as ChatGPT, excluding tools specialized in image generation or translation) for foreign language learning. Respondents were excluded if they failed to meet one or more of these conditions.

**Number of respondents:** 535

**Research company:** GMO Research & AI

**Incentive:** Panel points were awarded to respondents upon completion of the questionnaire.

**Informed consent:** Prior to responding, participants were informed of the following: (a) the questionnaire is anonymous and individual respondents will not be identified, and they were encouraged to answer honestly; and (b) the results will be processed in a manner that does not reveal personal information and are intended to be used for educational improvement and research purposes. Only those who consented to the use of the results for educational and research purposes were asked to respond.

**Language of the questionnaire:** Japanese

## A.2 Part 1: Screening Items

**1.** Is your native language Japanese, and did you study English in elementary, junior high, and high school?

*Yes / No* (“No”: excluded)

**2.** Have you been studying English and at least one foreign language other than English (a second foreign language) at university for 13 months or longer?

*Yes / No* (“No”: excluded)

**3.** Have you ever used generative AI (large language models such as ChatGPT, excluding tools specialized in image generation or translation) for foreign language learning?

*Yes / No* (“No”: excluded)

## A.3 Part 2: Questions

**Q1.** Please select your gender.

*Male / Female / Other / Prefer not to answer*

**Q2.** Please select your year of study.

*Undergraduate 1st year / 2nd year / 3rd year / 4th year or above / Graduate student / Other (free response)*

**Q3.** Please select the prefecture where your university is located.

*Selection from the 47 prefectures of Japan (drop-down menu)*

**Q4.** Please select the category closest to your faculty, department, or major. (Based on the classification used by the Japanese Ministry of Education, Culture, Sports, Science and Technology.)

*Humanities (literature, foreign languages, history, philosophy, etc.) / Social sciences (economics, political science, sociology, etc.) / Natural sciences (mathematics, physics, biology, chemistry, etc.) / Engineering / Agricultural sciences / Health sciences (medicine, pharmacy, nursing, etc.) / Home economics / Education /*

*Arts / Sports science / Interdisciplinary studies*

**Q5.** What is the approximate entrance examination *hensachi* (standardized score with a mean of 50) of the faculty or department you belong to?

*70 or above / 65–69.9 / 60–64.9 / 55–59.9 / 50–54.9 / 45–49.9 / 40–44.9 / 39.9 or below*

**Q6.** Please select the foreign language(s) other than English that you have been studying for 13 months or more (hereafter referred to as “second foreign language”). (Multiple selections allowed.)

*German / French / Chinese / Korean / Italian / Spanish / Portuguese / Russian / Arabic / Latin / Other (free response)*

**Q7.** Please indicate your self-perceived overall grades in English and your second foreign language (approximate grades when combining all foreign language courses, on a 100-point scale).

*90 or above / 80–89 / 70–79 / 60–69 / 50–59 / 49 or below*

**Q8.** Please select the generative AI services or AI translation apps you have used for studying English or your second foreign language. (Multiple selections allowed.) (Excluding tools specialized in image or music generation.)

*ChatGPT / Google Gemini / Claude / Microsoft Copilot / Perplexity AI / Grok / DeepSeek / Google Translate / DeepL Translator / Microsoft Translator (Bing Translator) / Papago / iPhone Translate app / Other (free response)*

**Q9.** When you use AI for studying English or your second foreign language, which device(s) do you use? (Multiple selections allowed.)

*PC / Tablet / Smartphone / Other (free response)*

**Q10-1.** Please indicate your average weekly AI usage time (including both translation apps and generative AI, and including use for purposes other than learning). Please enter the time in hours per week, up to one decimal place. For example, enter 0.5 (hours) for 30 minutes.

*Total usage time: ( ) hours [numeric, up to one decimal place]*

**Q10-2.** Of the AI usage time above, please indicate how much time you spent using AI for studying English or your second foreign language. Please enter the time in hours per week, up to one decimal place.

*Usage time for foreign language learning: ( ) hours [numeric, up to one decimal place]*

**Q11.** Please indicate when you started using AI for studying your second foreign language.

*Within 1 month of starting to study the second foreign language / 2–3 months after / 4–6 months after / 7–12 months after / 13 months or more after*

**Q12.** Do you feel anxious when you cannot use AI?

*Strongly agree / Agree / Don’t know / Somewhat disagree / Strongly disagree / Other (free response)*

**Q13.** Do you think that overuse of AI is having a negative impact on your study or sleep?

*Having a very negative impact / Having a negative impact / Don’t know / Not having much of a negative impact / Not having any negative impact at all / Depends on the situation / Other (free response)*

**Q14.** Do you feel that your ability to think for yourself has declined due to AI use?

*Strongly agree / Agree / Don’t know / Disagree / Strongly disagree / Depends on the situation / Other (free response)*

**Q15.** What do you think are the advantages of AI? Please select all that apply. (Multiple selections allowed.)

*It responds immediately / It is available 24 hours a day, 365 days a year / It is easy and convenient to use / It does not get angry when I make mistakes / I do not feel embarrassed asking basic questions or giving wrong answers / It is free to use / It can proofread and correct foreign language writing / It can be used for oral conversation practice / It answers anything (rich in information) / There are no particular advantages / Other (free response)*

**Q16.** What do you think are the disadvantages or problems of AI? Please select all that apply. (Multiple selections allowed.)

*Its writing style and voice are different from those of humans / Its answers are sometimes incorrect / I end up relying on AI too easily / Humans stop thinking carefully for themselves (decline in thinking ability) / One ends up using it for too long / Its answers are too lengthy / There are no particular disadvantages or problems / Other (free response)*

**Q17.** Is there a difference in how you use generative AI or AI translation apps for English versus your second foreign language? If so, please describe the difference specifically.

*Yes / No*

*If yes, please describe specifically (free response)*

[*Note: The following questions ask about foreign language learning in general, combining both English and your second foreign language. If there is a difference between English and your second foreign language, please answer based on whichever makes a stronger impression.*]

**Q18.** Do you enjoy studying foreign languages?

*Very enjoyable / Enjoyable / Neutral / Not very enjoyable / Not enjoyable at all / Depends on the situation / Other (free response)*

**Q19.** Do you find it difficult to study foreign languages?

*Very difficult / Difficult / Neutral / Not very difficult / Not difficult at all / Depends on the situation / Other (free response)*

**Q20.** Are you good at foreign languages?

*Very good / Good / Average / Not very good / Not good at all / Depends on the situation / Other (free response)*

**Q21.** What are your purposes for studying foreign languages? (Multiple selections allowed.)

*I want to speak a foreign language / I want to read books, etc. in a foreign language / I want to travel abroad / I want to study abroad / I want to live abroad for an extended period in the future / I want to learn about foreign cultures, history, etc. / I want to use a foreign language in my career / I want to use a foreign language for research / I want to broaden my international perspective / It is advantageous for job hunting / To earn credits and graduate from university / I have no particular purpose / Other (free response)*

**Q22.** Please indicate your average weekly study time for foreign languages (excluding class time). Please enter the time in hours per week, up to one decimal place. For example, enter 0.5 (hours) for 30 minutes.

*( ) hours [numeric, up to one decimal place]*

**Q23.** In which areas of foreign language learning have you used AI? Please select all that apply. (Multiple selections allowed.)

*Reading (reading comprehension exercises, translating foreign language into Japanese) / Writing (foreign language composition, etc.) / Listening (text-to-speech functions, etc.) / Speaking (conversation via Voice Mode, speech recognition, etc.) / Grammar / Vocabulary learning / Explanations of answers in textbooks or workbooks / Asking AI to explain things I do not understand in classes or exercises / Test preparation (including proficiency tests) / Summarization / Brainstorming ideas for foreign language presentations or essays / Proofreading and correction / Consultation on study methods / Consultation on concerns related to studying / Other (free response)*

**Q24.** Please indicate your reasons for using AI in foreign language learning. (Multiple selections allowed.)

*Because interacting with AI is enjoyable / Because learning is more efficient with AI / Because AI praises me / Because it is easier to ask AI questions than to ask my instructor / Because assignments are too difficult to complete on my own / Because I am busy and do not have enough study time / Other (free response)*

**Q25.** Have you ever used AI for homework in your foreign language classes?

*Yes / No*

*If you have used AI for foreign language homework, please state the reason (e.g., I could not complete it on my own). If you have not, please state the reason (e.g., completing it on my own is better for building my ability). (Free response)*

**Q26.** When you use AI for foreign language class homework, is lack of time a reason?

*Lack of time is the main reason / Lack of time is one of the reasons / Don’t know / Lack of time is not a factor / Depends on the situation / Other (free response)*

**Q27.** Have you ever submitted AI-generated output without modification as your answer for a foreign language assignment?

*Yes / No*

*If you have submitted AI-generated output without modification, please state the reason (e.g., it was not specifically prohibited; I was busy). If you have not, please state the reason (e.g., the instructor prohibited it). (Free response)*

**Q28.** When you use AI for foreign language learning, to what extent do you trust the output generated by AI?

*I trust it very much / I trust it to some extent / Don’t know / I don’t trust it very much / I don’t trust it at all / Depends on the area / Other (free response)*

**Q29.** When you use AI for foreign language learning, do you compare the output of multiple AI services? (For example, comparing Google Translate and ChatGPT.)

*I usually compare / I compare only when I have time or when I have doubts / Depends on the situation / I don’t compare very often / I usually don’t compare / Other (free response)*

**Q30.** In connection with foreign language learning, what do you do when you think AI-generated output might be incorrect? (Multiple selections allowed.)

*Look it up in a dictionary / Look it up using a different AI service / Ask the same AI again (probe further or regenerate) / Search the internet (non-AI) / Ask my instructor / Ask friends or senior students / Do nothing / I have never thought AI output was incorrect / Other (free response)*

**Q31.** Do you think it is easier to ask generative AI questions than to ask your foreign language instructor (i.e., you feel more comfortable asking AI)?

*Strongly agree / Agree / Don’t know / Somewhat disagree / Strongly disagree / Other (free response)*

**Q32.** Do you think you would have difficulties or impediments to foreign language learning if you could not use AI?

*Strongly agree / Agree / Don’t know / Somewhat disagree / Strongly disagree / Other (free response)*

**Q33.** Do you think using AI is helping you improve your foreign language proficiency?

*Strongly agree / Agree / Don’t know / Somewhat disagree / Strongly disagree / Other (free response)*

**Q34.** If there is anything else you would like to share about your use of AI in foreign language learning, please write freely.

*(Free response)*